\documentclass[12pt,letterpaper]{article}

\usepackage[margin=0.75in]{geometry}
\usepackage[T1]{fontenc}
\usepackage[utf8]{inputenc}
\usepackage{newtxtext,newtxmath}
\usepackage{microtype}

\usepackage{graphicx}
\usepackage{epstopdf}
\usepackage{multirow}
\usepackage{booktabs}
\usepackage{amsmath}
\usepackage{moreverb,url}
\usepackage{authblk}
\usepackage[
  colorlinks=true,
  linkcolor=blue,
  citecolor=blue,
  urlcolor=blue
]{hyperref}
\usepackage{float}

\title{\textbf{Witnessing Discrepant Multi-Agent Behavior in Wargaming Simulations}}

\author[1]{Anastasia S. Georgiou}
\author[2]{Zachary J. Grey}
\author[3,4]{Dimitris G. Giovanis\thanks{Corresponding author: \texttt{dgiovan1@jhu.edu}}}

\affil[1]{Hopkins Extreme Materials Institute / Johns Hopkins University, Baltimore, MD, USA}
\affil[2]{Applied \& Computational Mathematics Division / National Institute of Standards \& Technology, Boulder, CO, USA}
\affil[3]{Department of Civil \& Systems Engineering / Johns Hopkins University, Baltimore, MD, USA}
\affil[4]{Department of Applied Mathematics \& Statistics / Johns Hopkins University, Baltimore, MD, USA}

\date{}

\begin{document}

\maketitle
  \begin{abstract} 
\noindent
In multi-agent settings such as wargaming, movement can provide clues about the hidden policies and tactical roles guiding a group’s behavior. The challenge is to tell whether differences among the observed trajectories signal distinct behaviors or simply reflect natural variation. We present an interpretable geometry-aware framework for comparing multi-agent trajectory ensembles and distinguishing policy-linked behavior from reference collective motion. Using the StarCraft Multi-Agent Challenge as a controlled multi-agent wargaming testbed, we evaluate the framework in a mixed-policy setting containing an aggressive pursuit subgroup. The framework combines three analyses. Separable shape tensors describe agent trajectories, elastic functional analysis describes behavior features over time, and maximum mean discrepancy compares sets of observations. Together, these components capture maneuver organization, engagement dynamics, and distributional separation between behavioral regimes without requiring individual agent policy labels during representation construction or discrepancy scoring. Although demonstrated in wargaming simulation, the broader objective is to support interpretable behavior discrimination and operational situational awareness in settings where trajectory observations constitute one of the primary available sources of measurement.
  \end{abstract}
  \vspace{1.5em}


\section{Introduction}

In complex multi-agent environments such as autonomous swarms~\cite{hou2026swarm}, simulated wargaming scenarios~\cite{ma2026wargaming}, and distributed robotic systems~\cite{rizk2019robots}, 
the underlying policies 
governing agent behavior and communication among agents may be hidden or partially known.
Agent trajectories, however, are among the few consistently observable signals.
These trajectories record motion, but their patterns may also provide evidence of coordination and collective behavior. 
Our goal is therefore not just to track motion, but to use these patterns to reveal distinct policies and coordinated tactical roles within the group(s).
This problem is particularly important in adversarial and safety-critical settings, where detecting departures from expected behavior
based on motion alone may support situational awareness and downstream decision-making.

Raw trajectories, however, are difficult to compare directly. Agents may move seemingly randomly across different spatial scales, survive for different durations, and exhibit similar behaviors at different times---making meaningful behavioral differences difficult to discern. 
Policy-linked differences may also appear in engineered time-dependent features associated with an agent's trajectory, such as distance to an opposing formation or its local density. 
Although existing methods address related questions, many are not designed to identify and explain behavioral differences between groups of trajectories, as reviewed in Section~2.
More specifically, our objective is not to reconstruct policies directly.
Instead, we identify and characterize policy-linked behavioral structure from trajectory ensembles using interpretable and lightweight geometric and functional representations. That is, given samples of \textit{anticipated} agent behavior (i.e. a reference trajectory ensemble), can we create a methodology that identifies discrepancies in a newly observed trajectory ensemble? For example, imagine attempting to identify a needle in a haystack by taking draws (samples) from the larger pile. We know intrinsically how to distinguish one object from the other when we draw sets of samples---e.g., we anticipate a handful of hay but may discover a handful of hay which contains a sharp needle. The methodology we propose makes this procedure precise; 
given an anticipated population and a set of newly discovered samples, we compare the two and identify discrepancies.
Therefore, our goal is to do more than encode and summarize motion numerically: \textit{methods should distinguish meaningful departures from baseline behavior and reveal policy-linked structure in agent trajectories, automatically and without requiring a priori knowledge of individual agent policy labels}.

We combine three complementary views of the data. Geometric trajectory representations based on separable shape tensors (SSTs) \cite{grey2024explainable} encode global maneuver organization; functional data analysis~\cite{tucker2013generative} characterizes how engagement-related quantities evolve over time throughout an episode. Finally, an ensemble-level distribution comparison~\cite{grey2024explainable} summarizes the degree of separation between policy regimes across populations of trajectories. The main contributions of this paper are therefore: \vspace{-6pt}
\begin{itemize}
    \item[(i)] an interpretable geometry-aware framework for comparing multi-agent trajectory ensembles, \vspace{-6pt}
    \item[(ii)] a functional behavioral analysis that reveals nuanced engagement dynamics, and \vspace{-6pt}
    \item[(iii)] a distribution-level comparison framework capable of quantifying separation between behavioral regimes and localizing the discrepancy to trajectories associated with an embedded policy-distinct subgroup.\vspace{-6pt} 
\end{itemize}

Note that the objective of the proposed framework is not to identify specific agent policies, tactical strategies, or underlying intentions, but to delineate and characterize behavioral patterns and discrepancies from observed trajectories and derived feature functions. In this sense, the framework provides an interpretable representation of the observable manifestations of collective behavior without requiring explicit knowledge of the mechanisms governing individual agent decisions. The interpretation of these patterns is necessarily conditioned on the choice of observables and their mathematical representations.

\begin{figure}[H]
    \centering
    \includegraphics[width=1.0\linewidth]{ 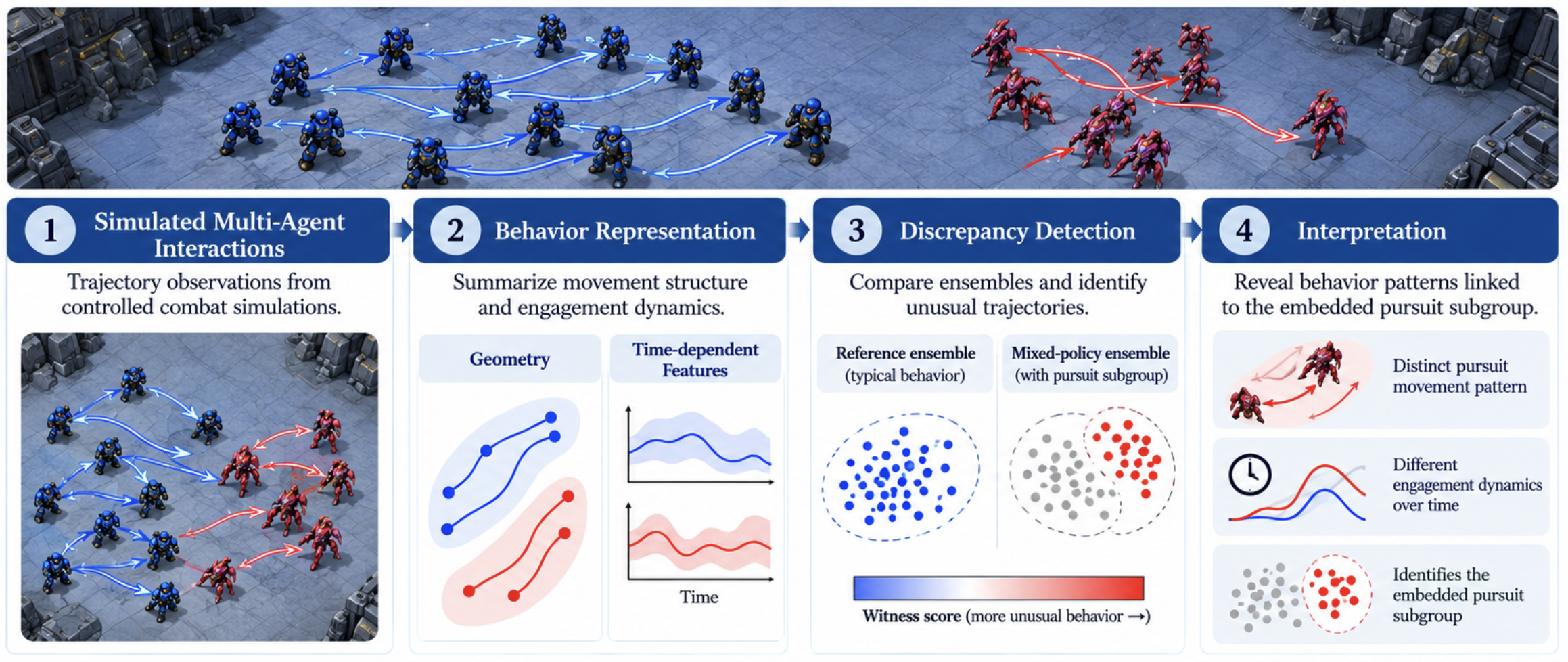}
    \caption{Overview of the proposed framework for detecting discrepant multi-agent behavior in wargaming simulations. Trajectory observations are  mapped to complementary behavioral representations and compared across ensembles to identify and interpret policy-linked deviations from a reference population.}
    \label{fig:workflow}
\end{figure}

Real operational data rarely provide ground-truth policies or controlled perturbations. 
We therefore use simulation to evaluate whether the proposed method can recover known policy-linked differences from trajectory observations.
The StarCraft Multi-Agent Challenge~\cite{samvelyan2019starcraft} provides a useful multi-agent wargaming testbed because it offers repeatable combat scenarios and agent-level trajectory data. 
It allows us to introduce known behavioral changes within a complex, coupled interactive setting. 
We evaluate a mixed-policy setting with 25 allied agents.
Five agents aggressively pursue the opposing team, while the remaining 20 follow a stochastic baseline policy that randomly selects among available actions.
Section~\ref{sec:methods_policy} further describes these policies.
Although this experiment serves as a simulated proof of concept, the broader aim is to support practical behavior discrimination and operational situational awareness in complex multi-agent environments where trajectory observations are the main available evidence. 
Figure~\ref{fig:workflow} summarizes the proposed workflow.

The remainder of the paper is organized as follows. Section~\ref{sec:background} reviews relevant work on trajectory-based behavior interpretation and positions the proposed framework within this literature.
Section~\ref{sec:study_design} describes the simulation setting, data generation, controlled policy configuration, and analysis methodology used in the study. Section~\ref{sec:results} presents the empirical results, organized  around geometric trajectory interpretation, engagement-related functional analysis, and ensemble-level distributional comparison. Section~\ref{sec:discussion} discusses practical interpretation and implications for policy delineation and situational awareness. Section~\ref{sec:limitations} outlines limitations and future directions, and Section~\ref{sec:conclusion} concludes.

\section{Related Work}
\label{sec:background}


Classical trajectory-analysis methods compare paths using similarity measures such as dynamic time warping, longest common subsequence, and Fréchet-type distances~\cite{zheng2015trajectorymining,toohey2015trajectory}.
The resulting pairwise distances can be used for clustering or classification.
However, the results are sensitive to how the trajectories are represented and aligned. 
A single distance may also show that two groups differ without explaining whether the difference comes from path shape, spatial scale, or timing.

Supervised trajectory classification methods instead assign trajectories or trajectory segments to predefined behavioral classes~\cite{zheng2015trajectorymining}. 
In multi-agent domains, learned or engineered features of coordinated motion can be used to classify team behavior~\cite{ziyi2023bball}. 
These methods require known classes and labeled training data.
In the present study, policy labels are withheld from representation construction and used only for \textit{post hoc} validation. The proposed framework instead produces continuous discrepancy scores; these could be validated against known policy assignments when such labels are available.

Trajectory-prediction models address a different objective. Representative approaches include Social-LSTM~\cite{alahi2016social}, which uses long short-term memory (LSTM) networks; Social-GAN~\cite{gupta2018social}, which uses generative adversarial networks (GANs); and Trajectron++, a graph-structured, recurrent, probabilistic deep generative model based on a conditional variational autoencoder (CVAE)~\cite{salzmann2020trajectron}.
These approaches are well suited for anticipating future positions in pedestrian, traffic, robotic, and other multi-agent domains: they are optimized for predictive accuracy, whereas our goal is to identify and explain behavioral differences between groups of observed trajectories.

Related deep trajectory representation-learning methods identify embeddings from unlabeled, offline trajectories that support similarity search, clustering, or downstream prediction tasks~\cite{li2018t2vec,chang2023trajcl}. 
Multi-agent behavior-discovery methods more directly target latent behavioral organization.
\emph{Beyond Rewards}~\cite{omidshafiei2022beyond} discovers joint and local behavior clusters from offline observational traces, while VO-MASD~\cite{chen2024variational} extracts latent skills and subgroup coordination patterns. 
Although these methods do not require policy labels, they often rely on trained neural representations whose learned coordinates need not correspond directly to interpretable aspects of behavior~\cite{taghizadeh2021meaningful}.

Imitation-from-observation and inverse reinforcement learning infer generative explanations for observed behavior.
GAIfO~\cite{torabi2018generative} uses state-only demonstrations to train policies that reproduce observed behavior, whereas inverse reinforcement learning seeks a reward function that explains demonstrated actions~\cite{ng2000irl,abbeel2004apprenticeship}. 
Taken together, this literature does not directly address our goal of comparing unlabeled groups of trajectories. 
We aim for a simple, interpretable method that identifies which trajectories differ from a reference ensemble and what the differences arise from. 


\section{Methodology}
\label{sec:study_design}

\subsection{Data Generation and Trajectory Construction}
\label{sec:data}

We generate the trajectory ensembles using the StarCraft Multi-Agent Challenge (SMAC)~\cite{samvelyan2019starcraft}.
SMAC is built on top of the StarCraft II Learning Environment (SC2LE)~\cite{vinyals2017StarCraft}, which exposes standardized observations, actions, rewards, replay data, and episode control through the PySC2 interface to the StarCraft II game engine.
We restrict attention to the standard \texttt{25m} scenario, which consists of two opposing teams of 25 Terran Marines on a flat map without terrain obstructions or environmental objects. The simulated Terran Marines do not possess specialized abilities (for example, shields, cloaking, or regeneration).
This scenario was chosen to reduce confounding from terrain variation and heterogeneous agent capabilities.

Trajectory ensembles are constructed by running ten independent episodes for each policy setting (the reference policy and the mixed-policy settings, described below). 
We hold the scenario fixed and vary only the random seed, which changes the agents’ initial random choices and the interactions that follow.
At each time step, we record the global two-dimensional position of every living agent as a \textit{trajectory}.
Episodes terminate when one team has been eliminated. 
Each agent trajectory is subsequently treated as an individual trajectory instance within the broader ensemble analysis.

\subsection{Mixed-Policy Setting}
\label{sec:methods_policy}

To facilitate the interpretation and validation of the proposed methodology, we employ controlled policy configurations that introduce known behavioral differences
within a multi-agent system. The choice of policies is motivated by the need to generate interpretable collective behavior rather than to reproduce realistic or optimal agent strategies. The proposed methodology operates on the resulting observations without requiring explicit knowledge of the underlying policies.

We consider two configurations: a reference allied-policy configuration and a mixed-policy configuration. In the reference configuration, all allied agents follow a stochastic ``panic'' policy, whereby each agent randomly
selects, at each timestep, from its currently available action set, consisting of all actions feasible in its current state---moving in an available direction, attacking
an opponent when an attack is possible, or taking no action. The resulting collective motion provides a reference ensemble against which the emergence of prescribed
behavioral patterns can be assessed.

In contrast, the mixed-policy configuration introduces a  controlled source of behavioral heterogeneity by assigning  five of the 25 allied agents an aggressive pursuit policy, 
in which they advance directly toward the centroid of the  currently alive enemy formation at each timestep. 
If that movement is blocked, the agent randomly selects  another legal action: moving in a different direction,  attacking an enemy in range, or remaining still. The remaining 20 allied agents continue to follow the 
baseline panic policy. This configuration provides a  known behavioral perturbation against which the ability  of the proposed methodology to identify and characterize 
collective behavioral differences can be assessed.

In both the reference and mixed-policy configurations,  the allied agents engage adversarial agents that follow 
the default SMAC policy, namely, StarCraft II's built-in  scripted game AI, which uses handcrafted heuristics to  attack the allied agents. These heuristics are not exposed 
by StarCraft II~\cite{samvelyan2019starcraft}.


\subsection{Trajectory Representation \& Ensemble Comparison}
\label{sec:methodology}

We analyze the trajectory ensembles using separable shape tensors (SSTs)~\cite{grey2024explainable,grey2023separable}, elastic functional data analysis~\cite{tucker2013generative}, and maximum mean discrepancy~\cite{gretton2012kernel}.

\subsubsection{Geometry-Aware Trajectory Representation}
\label{sec:SST}

The SST representation separates each path into its overall maneuver pattern and the spatial region covered by that maneuver.
We begin by expressing each agent trajectory in a form suitable for SST construction.
Mathematically, an agent trajectory over time is a continuous, bounded, centered curve $c(t) = (x(t), y(t))^{\top} \in \mathbb{R}^2$ where $x$ and $y$ represent horizontal and vertical directions of motion in the plane. This is easily generalized to $d$-dimensional curves making the analysis extensible to a more general motion but in our examples, $d=2$. However, we do not have access to $c(t)$ at a continuous time $t \in [0,T]$ but instead acquire snapshots of agent trajectories periodically over different \textit{episodes}. Hence, for a single agent within a single episode, $t$ represents a discrete index which can be written as rows of a matrix, $X_i = (c_i(1),c_i(2),\dots,c_i(T_i))^{\top} \in \mathbb{R}^{T_i \times 2}$ such that index $T_i$ is the terminal index for the $i$-th agent in the episode. 

\begin{figure}[H]
    \centering
    \includegraphics[width=0.3\linewidth]{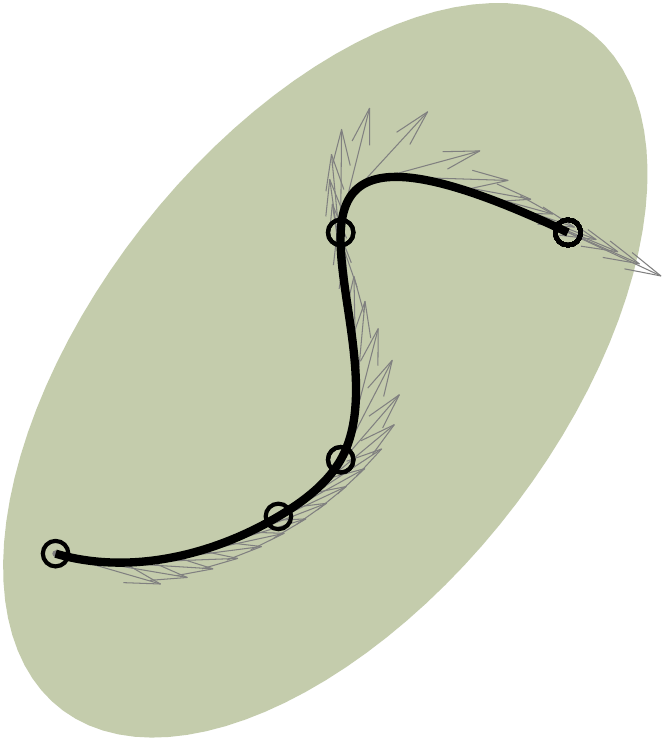}
    \hspace{2em}
    \includegraphics[width=0.5\linewidth]{ 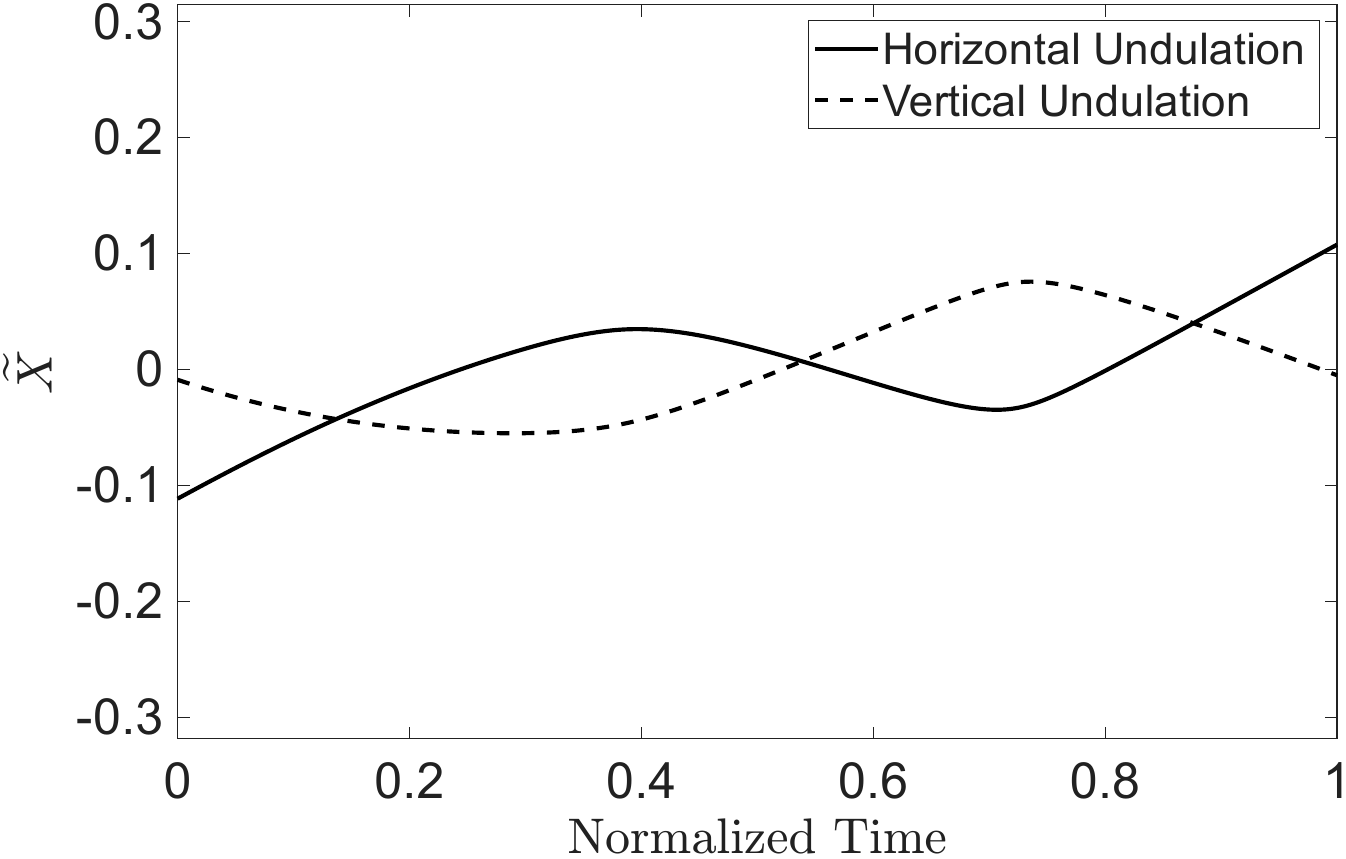}
    \caption{Illustration of the SST decomposition. Left: the generalized-scale factor \(P\) describes the anisotropic region covered by the trajectory. Right: the columns of \(\widetilde X\) describe the normalized horizontal and vertical undulations over the common parameter domain. Arrows indicate orientation at quadrature nodes; larger circles denote observed trajectory samples
    }
    \label{fig:traj_SST}
\end{figure}

Since each terminal index, $T_i$, for any given agent and episode may differ, we utilize the fixed reparametrizations of~\cite{grey2024explainable} to collocate trajectories at $n$ \textit{fixed} quadrature nodes using cubic spline interpolation with ``clamped'' endpoints over start time to termination. This offers matrices of fixed size, $X_i\in \mathbb{R}^{T_i \times 2} \mapsto X_i \in \mathbb{R}^{n \times 2}$, for encoding each trajectory from any given episode. Because every trajectory is collocated to the same $n$ nodes over a unit length curve, the
resulting representation $(\widetilde{X}_i, P_i)$ is invariant to episode
duration $T_i$: the generalized scale $P_i$ encodes the spatial
covered-ground and $\widetilde{X}_i$ encodes the maneuver shape, neither
of which depends on how long the agent remained active. Consequently, the SST representation intentionally removes episode duration. Duration and survival time can be retained separately as scalar features when needed. Following ~\cite{grey2024explainable}, the $i$-th agent's reparametrized trajectory can be naturally decomposed into separate factors of covered-ground, $P_i$ (generalized scale) and nonlinear maneuvers, $\widetilde{X}_i$, over that covered-ground (undulations). This is achieved by a weighted polar decomposition,
\begin{equation} \label{eq:wgt_Polar}
    \sqrt{W}X_i = \widetilde{X}_i P_i \quad \text{where} \quad
    \widetilde{X}_i^{\top}\widetilde{X}_i = I \quad \text{and} \quad
    P_i = P_i^{\top} \succ 0 .
\end{equation}
where $W=\text{diag}(w_1,\ldots,w_n)$ denotes the quadrature-weight matrix. By uniqueness of the symmetric positive-definite polar factor,
\begin{equation}\label{eq:P_cov}
P_i = \big(X_i^{\top} W X_i\big)^{1/2} = \Sigma_i^{1/2},
\qquad
\Sigma_i = \sum_{t} w_t\, c_i(t)\,c_i(t)^{\top},
\end{equation}
where $\Sigma_i$ is the quadrature-weighted second-moment matrix of the centered trajectory. Its eigendecomposition
$P_i = R_i \Lambda_i R_i^{\top}$ yields the principal axes $R_i$ and
one-standard-deviation semi-axis lengths $\Lambda_i$ of the
covered-ground ellipse. Thus $P_i$ is the symmetric positive-definite (SPD) square root of the planar
covariance rather than the covariance itself. This linear algebraic decomposition constitutes a (weighted) polar decomposition where the weights $\sqrt{W}$ correspond to a numerical integration rule---i.e., a square-root quadrature decomposition (SRQD). Figure~\ref{fig:traj_SST} offers a graphical explanation of the SRQD.

With SRQD mapping each curve to the decomposed pair $(\widetilde{X}_i, P_i)$, we aggregate \textit{ensembles} of these random matrices partitioned into allies and adversaries over several episodes.
Across ten episodes of the mixed-policy setting, the allied and adversarial trajectories form two SST ensembles  $\lbrace X \rbrace_{\text{allies}} \mapsto \lbrace (\widetilde{X}, P) \rbrace_{\text{allies}}$ and $\lbrace X \rbrace_{\text{adversaries}} \mapsto \lbrace (\widetilde{X}, P) \rbrace_{\text{adversaries}}$ as \textit{sets of SSTs} containing 250 elements each.
Following~\cite{grey2024explainable}, we subsequently map each trajectory to geometry-aware normal coordinate representations over separate, underlying matrix manifolds,
\begin{equation}
\lbrace z_i \rbrace = \Phi(\lbrace X_i \rbrace) \in \mathcal{M},
\qquad
\mathcal{M} \subseteq \mathcal{G}(d,n)\times \mathcal{S}^{d}_{++},
\end{equation}
where \(\mathcal{G}(d,n)\) denotes the Grassmann manifold of \(d\)-dimensional linear subspaces of \(\mathbb{R}^n\) \cite{bendokat2020grassmann}, and \(\mathcal{S}^{d}_{++}\) denotes the manifold of \(d\times d\) symmetric positive definite (SPD) matrices.

The purpose of the mapping $\Phi$ is to enforce the explicit constraints in~\eqref{eq:wgt_Polar} for definition of undulation, $\widetilde{X}$, and generalized scale, $P$. The matrix $P$ describes the generalized scales of the motion which approximates the covered region as the ellipse depicted in Figure~\ref{fig:traj_SST}. This square-root planar covariance $P \in \mathcal{S}^{d}_{++},$ summarizes overall scale and symmetric anisotropic spread associated with the trajectory. Distances between SPD matrices are computed using affine-invariant Riemannian geometry,
\begin{equation} \label{eq:SPD_dist}
d_{\mathrm{SPD}}(P_1,P_2)
=
\left\|
\log\!\left(
P_1^{-1/2} P_2 P_1^{-1/2}
\right)
\right\|_F
\end{equation}
where \(\log(\cdot)\) denotes the matrix logarithm and \(\|\cdot\|_F\) is the Frobenius norm.
In a complementary fashion, the matrix \(\widetilde{X}_i\) spans a \(d\)-dimensional subspace of $\mathbb{R}^n$ that captures the `undulation' of the trajectory \textit{separately from scale and orthogonal actions} (equivalent up to scales, rotations, and reflections). Thus, the corresponding point on the Grassmannian is an equivalence class,
\begin{equation}
[\widetilde{X}]
=
\{\widetilde{X} M : M\in GL(d)\},
\end{equation}
where \(GL(d)\) denotes the general linear group---i.e., the set of invertible $d$-by-$d$ matrices. Consequently, undulation as a separation of scale depends only on the subspace itself and not on the particular basis used to represent the trajectory---i.e., nonlinear maneuvers are subspaces. The polar factor $\widetilde{X}_i$ produces one canonical orthonormal (Stiefel)
representative of this class and any two orthonormal representatives differ by an
element of the orthogonal group $O(d)\subset GL(d)$. Thus, distances between undulations as subspaces are computed intrinsically on the Grassmannian through principal angles. Given two subspaces represented by orthonormal bases \(\widetilde{X}_1\) and \(\widetilde{X}_2\), the principal angles are obtained from the singular values of $\widetilde{X}_1^\top \widetilde{X}_2.$
The corresponding Grassmann geodesic distance becomes
\begin{equation} \label{eq:Gr_dist}
d^2_{\mathcal{G}}([\widetilde{X}_1],[\widetilde{X}_2])
=
\sum_{k=1}^d \theta_k^2.
\end{equation}
The principal-angle distance
in~\eqref{eq:Gr_dist} is computed from orthonormal bases but is invariant
to the choice of representative, so it depends only on the subspace. Both~\eqref{eq:Gr_dist} and~\eqref{eq:SPD_dist} can naturally be combined to form a \textit{product metric}~\cite{grey2024explainable}. Intuitively, the Grassmannian component captures the dominant maneuver structure associated with a trajectory while the SPD component captures generalized scale approximating covered-ground paired with that maneuver. 

In practice, the SST geometric representation is used to compare trajectories from an ensemble of agents across episodes and to identify departures from the reference ensemble---i.e., explainable binary classification~\cite{grey2024explainable}. To summarize variability across an ensemble, the manifold-valued samples are mapped to a common tangent space centered at an intrinsic mean of the manifold \cite{fletcher2004principal}, where reduced $r$-dimensional structure can be examined through normal coordinates as a latent space for downstream comparison and visualization~\cite{grey2024explainable}. 

\subsubsection{Elastic Functional Data Analysis}\label{sec:fda}

While the geometric trajectory representation captures global maneuver organization from agent positions, it does not directly describe how engagement-related behavior evolves over the course of an episode. 
We therefore complement the trajectory geometry with a scalar behavioral feature represented as a time-parameterized curve.
We choose to analyze one feature: the distance from each agent to the opposing team center of mass, which provides an interpretable proxy for approach, retreat, and engagement dynamics.

Let \(p_{i,t}\in\mathbb{R}^2\) denote the position of agent \(i\) at timestep \(t\), and let \(A_t\) and \(E_t\) denote the sets of alive allied and adversarial agents, respectively. The allied and adversarial centers of mass are computed at each timestep using only agents alive at that time,
\begin{equation}
c^{\mathrm{ally}}_{t}
=
\frac{1}{|A_t|}
\sum_{j\in A_t} p_{j,t},
\qquad
c^{\mathrm{enemy}}_{t}
=
\frac{1}{|E_t|}
\sum_{j\in E_t} p_{j,t}.
\end{equation}
For each alive agent, the distance to the opposing team center is defined as
\begin{equation}
d^{\mathrm{opp}}_{i,t}=
\begin{cases}
\|p_{i,t}-c^{\mathrm{enemy}}_{t}\|,
& i\in A_t,\ |E_t|>0,\\[4pt]
\|p_{i,t}-c^{\mathrm{ally}}_{t}\|,
& i\in E_t,\ |A_t|>0.
\end{cases}
\end{equation}
This feature measures each agent's proximity to the opposing formation. Decreasing values indicate approach or engagement, while increasing values indicate retreat, separation, or delayed contact.

Because agents can be eliminated at different times, each agent's feature trajectory is parameterized over its own lifetime. Let \(t_i^{\mathrm{start}}\) and \(t_i^{\mathrm{end}}\) denote the first and final timesteps for which agent \(i\) is alive. We define an agent-normalized time coordinate
\begin{equation}
\tau_i
=
\frac{t-t_i^{\mathrm{start}}}
{t_i^{\mathrm{end}}-t_i^{\mathrm{start}}},
\qquad
\tau_i\in[0,1].
\end{equation}
This normalization differs from the cubic spline interpolation used in Section~\ref{sec:SST}; both offer invariance to episode duration.

The normalized behavioral feature curves are analyzed using elastic functional data analysis (FDA)~\cite{tucker2013generative}, which separates temporal variability from variability in behavioral magnitude and shape. This distinction is particularly important in multi-agent environments because similar engagement behaviors may occur at different times or evolve at different temporal rates across agents and episodes.
Let \(f_i(\tau)\) denote the normalized scalar behavioral feature trajectory associated with agent \(i\). Each curve is represented using its square-root slope function (SRSF),
\begin{equation}
q_i(\tau)
=
\operatorname{sign}\!\left(f_i'(\tau)\right)
\sqrt{|f_i'(\tau)|}.
\end{equation}
On each agent's trajectory (comprised only of their own lifetime) the masked feature samples are interpolated by a clamped cubic spline, which is $C^2$; hence $f_i$ is continuously differentiable and its SRSF $q_i \in L^2$ is well defined.

To align trajectories exhibiting similar behavioral patterns at different normalized times, we introduce a time-warping function \(\gamma\). Let \(\Gamma\) denote the set of smooth, strictly increasing functions $\gamma:[0,1]\rightarrow[0,1]$ that preserve the interval endpoints. Under a time warping \(\gamma\in\Gamma\), the SRSF transforms according to $(q_i,\gamma)(\tau)
=
q_i(\gamma(\tau))
\sqrt{\gamma'(\tau)}.$ For each trajectory, the optimal warping function is computed relative to a reference SRSF \(q_{\mathrm{ref}}\), taken here to be the intrinsic mean of the ensemble:
\begin{equation}
\gamma_i^*
=
\arg\min_{\gamma\in\Gamma}
\left\|
q_{\mathrm{ref}}-(q_i,\gamma)
\right\|_{L^2}.
\end{equation}

The aligned SRSF for trajectory \(i\) is then $\tilde q_i(\tau)
=
(q_i,\gamma_i^*)(\tau).$ This procedure produces two complementary representations for each trajectory:\vspace{-6pt}
\begin{itemize}
    \item \textbf{Aligned SRSF} \(\tilde q_i\): captures amplitude variability after timing differences have been removed,\vspace{-6pt}
    \item \textbf{Warping function} \(\gamma_i^*\): captures phase (timing) variability.\vspace{-6pt}
\end{itemize}

Vertical functional principal component analysis (vPCA) is subsequently performed on the aligned SRSFs to summarize variability in behavioral magnitude and shape, while horizontal functional PCA (hPCA) is performed on the estimated warping functions to summarize temporal variability (phase). In the present context, hPCA captures when engagement-related behavior occurs relative to an agent’s normalized lifetime, whereas vPCA captures differences in the magnitude and aligned shape of the behavioral feature trajectory.

\subsubsection{Ensemble-Level Distribution Comparison}
\label{sec:methods_witness}

At the ensemble level, we use maximum mean discrepancy (MMD)~\cite{gretton2012kernel}, following the distributional comparison framework of~\cite{grey2024explainable}, to compare the distributions of baseline and perturbed trajectory representations. MMD is a nonparametric kernel-based two-sample measure that quantifies population-level differences in the geometric and functional representation spaces without assuming a parametric distribution.
Let $\{z_i\}_{i=1}^{N},
~
\{z'_j\}_{j=1}^{M},$ denote two ensembles of trajectory representations corresponding to different policy settings. Both ensembles are expressed in the shared $r$-dimensional normal
coordinates obtained by the log map at the intrinsic mean (Section~\ref{sec:methodology}), so $z_i, z'_j \in \mathbb{R}^r$. On this Euclidean tangent space we use the Gaussian radial basis kernel
\begin{equation}
    k(z,z') = \exp\!\left(-\tfrac{1}{2\sigma^2}\,\|z-z'\|_2^2\right),
\end{equation}
which is characteristic on $\mathbb{R}^r$; the bandwidth $\sigma$ is set by the median pairwise-distance heuristic.  In this case, $\mathrm{MMD}=0$ if and only if the two induced distributions are equal in the chosen
representation. In contrast, a Gaussian kernel formed by exponentiating the squared affine-invariant SPD or Grassmann geodesic distance is not guaranteed to be positive definite in general, motivating the use of the Euclidean tangent representation for MMD. When dimensionality reduction is applied, the equality characterized by MMD pertains to the retained coordinates rather than to the full manifold-valued distributions.

Within the MMD framework, we use the empirical witness function to identify which trajectories contribute most strongly to the distributional discrepancy. 
For two ensembles
\(\{z_i\}_{i=1}^{N}\) and \(\{z'_j\}_{j=1}^{M}\), the empirical witness function is
\begin{equation}
\widehat w(z)
=
\frac{1}{N}\sum_{i=1}^{N} k(z,z_i)
-
\frac{1}{M}\sum_{j=1}^{M} k(z,z'_j).
\end{equation}
Positive and negative values indicate regions of the representation space where one ensemble has greater kernel density than the other. 
Evaluating \(\widehat w\) at each trajectory representation gives a
trajectory-level witness score. In our ordering, the first ensemble is the
baseline and the second is the mixed-policy ensemble. Positive witness values
therefore drive discrepancy associated with the baseline
ensemble, whereas negative values indicate trajectories driving discrepancy associated more strongly with the mixed-policy ensemble. The magnitude
\(\lvert\widehat w(z)\rvert\) measures the strength of this association while ensemble membership opposite of the corresponding sign of the witness function can indicate mixing---an element which drives discrepancies associated with the ensemble for which it is not a member. Thus, for the witness visualizations, trajectories are separated by witness sign according to ensemble membership and colored by absolute witness magnitude within each panel---identifying the elements which are members of the ensemble that drive the discrepancies in that set. For recovery of the known pursuit subgroup, feature-specific witnesses are ordered from the
most negative to the most positive score because the negative direction is
associated with the mixed-policy ensemble.
For product representations, witness scores may be computed on individual factors, such as Grassmann and SPD coordinates for SSTs or hPCA and vPCA scores for FDA (explained in Section~\ref{sec:fda}). We also consider a joint witness score combining both factors. Because each factor is evaluated with an independently chosen median-bandwidth kernel, the raw witness values are not on a common scale; combining them directly would allow the noisier or larger-magnitude factor to dominate. We therefore normalize each factor witness by its absolute maximum before combining: 
\begin{equation}
{
\widehat w_{\mathrm{joint}}(z)
=
\frac{\widehat w_1(z)}{\displaystyle\max_z |\widehat w_1(z)|}
+
\frac{\widehat w_2(z)}{\displaystyle\max_z |\widehat w_2(z)|},
}
\end{equation}
{ where \(\widehat{w}_1\) and \(\widehat{w}_2\) are the factor-wise witness functions. Normalization places their contributions on a common scale, while the signed sum preserves the direction of each factor-wise discrepancy. Contributions with the same sign reinforce one another, whereas contributions with opposing signs partially cancel. Consequently, a large value of \(\lvert\widehat{w}_{\mathrm{joint}}(z)\rvert\) may reflect strong evidence from one factor or concordant evidence from both; the individual factor-wise scores indicate which representation drives the discrepancy. 

For comparison, we construct Euclidean \(L^2\)-PCA baselines using standard
PCA~\cite{Jolliffe2002Principal} applied to vectorized trajectories---stacking flattened $2n \times 1$ snapshots of agent movements aggregated over columns of a matrix. For the SST comparison, PCA is applied to time-normalized spatial trajectories. For the FDA comparison, PCA is applied to the normalized, unaligned distance-to-opponent feature trajectories. In all cases, reduced dimensionality, $r$, is chosen arbitrarily as the first five modes to project noisy variations in trajectories into a reduced dimension support of maneuver features. This selected dimensionality captures the dominant modes of variation and is made common among each PCA or tangent-PCA basis expansion.

MMD witness scores are computed in the retained PCA score spaces of matching dimensionality ($r=5$) using the same kernel procedure.
We use these witness scores descriptively rather than as part of a formal MMD hypothesis test. 
We assess their practical relevance by measuring how well the resulting trajectory rankings recover the held-out pursuit subgroup, using precision and recall.

\section{Results}
\label{sec:results}

We evaluate the framework on the mixed-policy setting described in Section~\ref{sec:methods_policy}. 
Adversarial trajectories are used to study unknown policy variations within a common ensemble. 
Allied trajectories with known policy discrepancies are used for label-based validation because the allied pursuit-policy subgroup is known. 
Allied policy labels are withheld during representation construction and MMD witness-score computation and are used only to evaluate how well the resulting rankings recover the pursuit subgroup.
The descriptive distance plots and MMD witness plots serve different purposes. 
Distance from the representation mean identifies unusual trajectories \textit{within} the adversarial ensemble, whereas the MMD witness score identifies trajectories associated with differences between the allied baseline and allied mixed-policy ensembles (i.e. \textit{between} ensembles). 
We first examine the raw trajectory patterns and then analyze trajectory geometry and engagement dynamics using the SST and FDA representations, respectively.



\subsection{Raw Trajectory Patterns}
\label{subsec:results_raw_trajectory_patterns}

Figure~\ref{fig:results_raw_overview} contrasts representative trajectories from the baseline and mixed-policy settings. The baseline panic policy produces irregular collective motion.
This pattern reflects the random feasible-action selection by allied agents. In the mixed-policy setting, the pursuit subgroup advances more directly toward the opposing formation.
This advancement produces structured departures from the surrounding baseline motion.


\begin{figure}[t]
    \centering



    \begin{minipage}{0.95\linewidth}
        \centering
        \includegraphics[trim=0bp 0bp 0bp 0bp,clip,width=\linewidth]{ 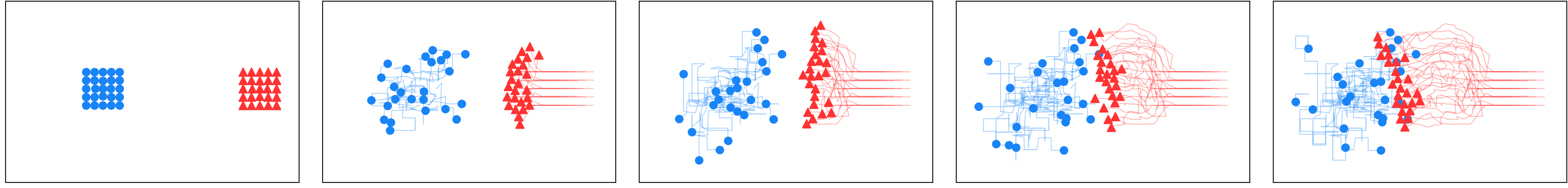}\\[-2pt]
        \textbf{(a) Baseline panic reference}
    \end{minipage}

    \vspace{0.4cm}

    \begin{minipage}{0.95\linewidth}
        \centering
        \includegraphics[trim=0bp 0bp 0bp 0bp,clip,width=\linewidth]{ 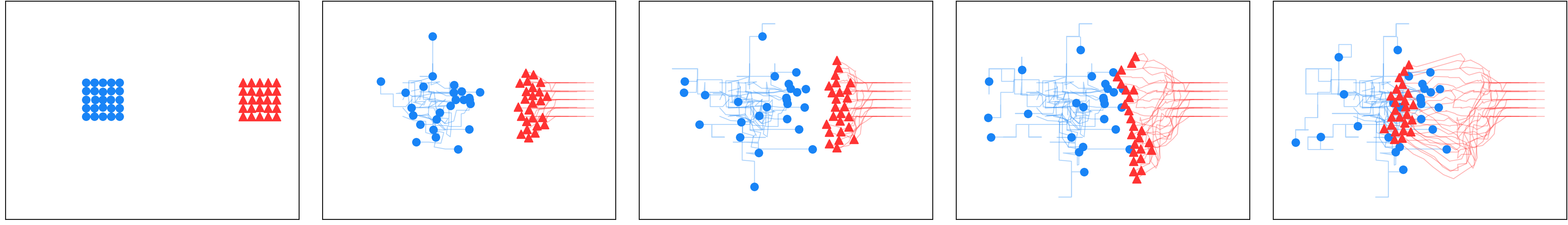}\\[-2pt]
        \textbf{(b) Mixed-policy setting with aggressive pursuit subgroup}
    \end{minipage}

    \caption{Representative raw trajectories for the baseline panic ensemble and the controlled mixed-policy setting. Even over the sequence of snapshots, it is difficult to visually distinguish the discrepant behavior. Allied agents begin on the left; adversaries (red) begin on the right.}
    \label{fig:results_raw_overview}
\end{figure}

\subsection{Geometry-Aware Trajectory Analysis}
\label{subsec:results_geometry_aware}

We first examine global maneuver organization using separable shape tensors (SSTs). 
Figure~\ref{fig:results_sst_structure} summarizes the SST representation of the allied and adversarial trajectories. Small product-metric distances~\cite{grey2024explainable} indicate trajectories close to the dominant average maneuver, whereas large distances identify outlying departures.
This reveals previously unknown characteristic behavioral patterns in the adversary trajectory ensemble. Qualitatively, examination of Figure~\ref{fig:results_sst_structure} suggests that trajectories with the smallest distances exhibit a consistent spatial pattern, characterized by agents approaching the allied formation from its sides rather
than directly from the front. Trajectories with larger distances exhibit substantial departures from this characteristic behavior, potentially reflecting the coupled dynamics of the two interacting teams.

\begin{figure}
    \centering
    \includegraphics[width=0.5\linewidth]{ 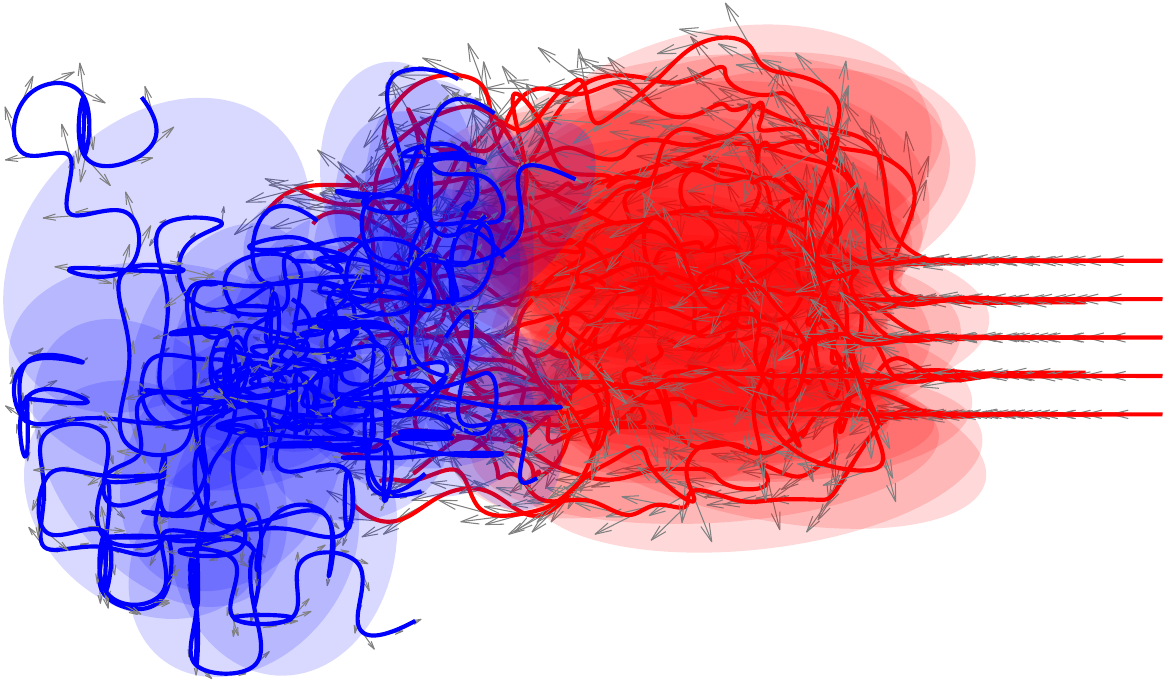}
    \includegraphics[width=0.475\linewidth]{ 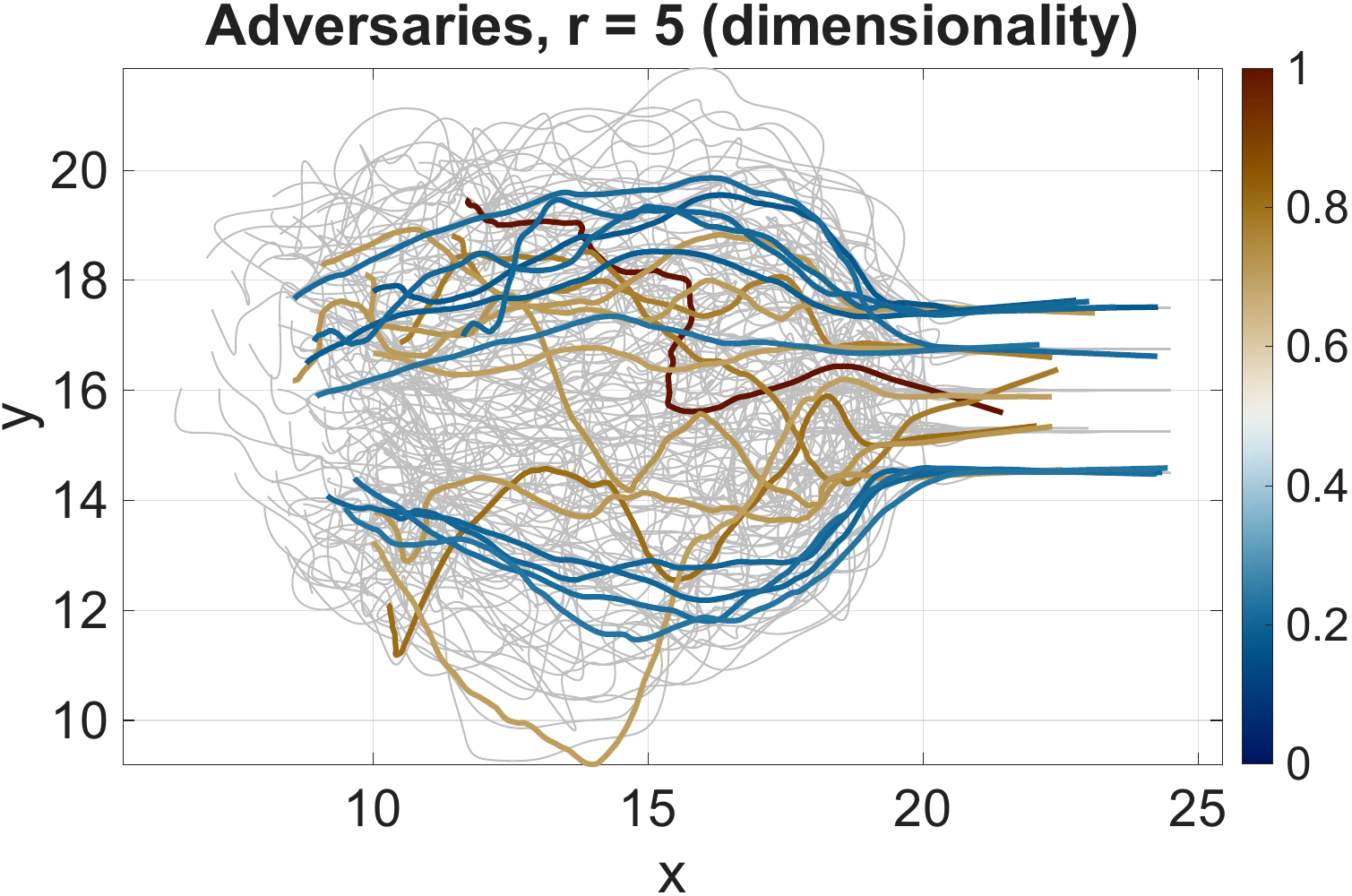}
    \caption{Separable shape tensor (SST) analysis of the trajectory ensemble. Left: covered-ground approximations for allied agents in blue and adversarial agents in red. Right: trajectories colored by SST product-metric distance from the intrinsic mean after reduced-rank regularization (\(r=5\)), highlighting dominant maneuvers and outlying departures.}
    \label{fig:results_sst_structure}
\end{figure}

We next compare the baseline panic and mixed-policy ensembles using SST-based MMD witness scores (Figure~\ref{fig:results_sst_mmd_witness}). 
Most trajectories with large witness scores appear to be pursuit agents. Figure~\ref{fig:results_witness_pr_comparison}(a) compares this ranking with the held-out pursuit labels.
\begin{figure}
    \centering
    \includegraphics[width=1\textwidth]{ 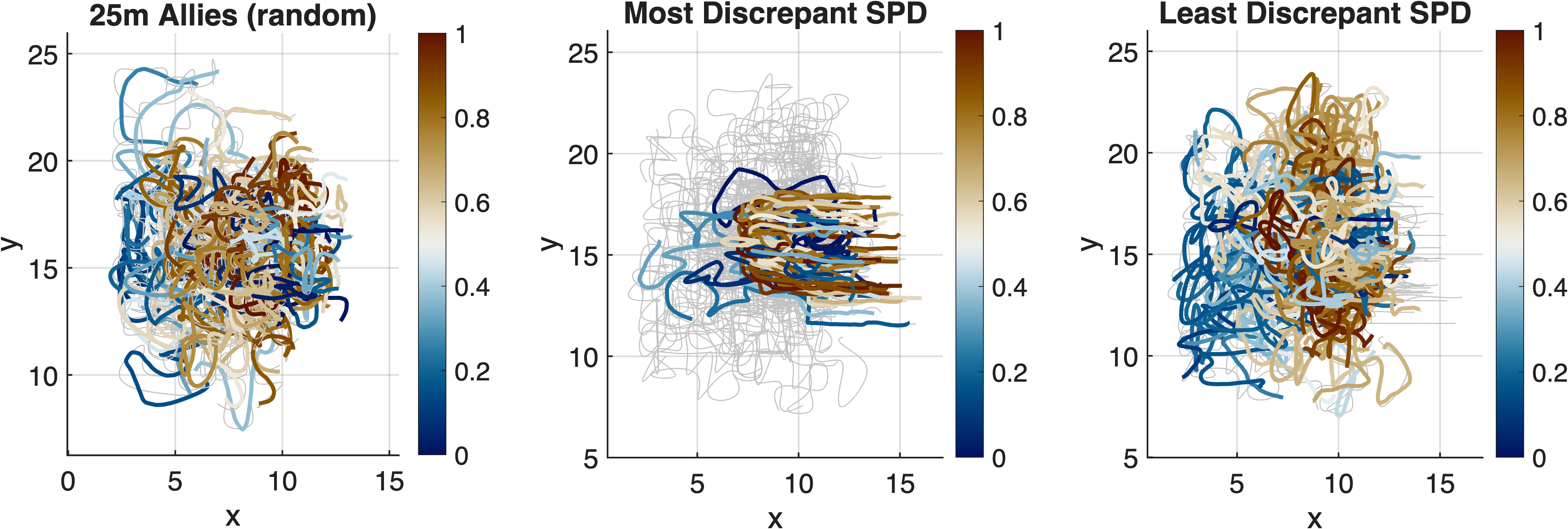}
    \caption{SPD-factor MMD witness visualization using SST-derived trajectory representations. The left panel shows the baseline ensemble. The center and right panels show mixed-policy trajectories separated by most and least discrepant SPD witness scores.
    Within each panel, colors represent absolute witness magnitudes normalized independently by the maximum absolute witness magnitude of the corresponding subset. Thus, a value of one identifies the trajectory with the largest absolute witness magnitude within that subset. Neither the colors nor the normalized numerical values are directly comparable across panels.}
    \label{fig:results_sst_mmd_witness}
\end{figure}
In the mixed-policy allied ensemble, 50 of 250 allied trajectories correspond to pursuit agents, giving a population rate of \(0.20\). 
Precision above \(0.20\) therefore indicates enrichment for pursuit agents relative to random selection. 
The joint SST and SPD witness
methods achieve approximately 85\% precision and recall when selecting the 50 highest-ranked trajectories, indicating that the selected subset predominantly contains trajectories generated by pursuit agents
and captures most of the pursuit-agent trajectories in the ensemble.
The \(L^2\)-PCA baseline also shows enrichment, but with lower precision than the SPD witness.
In contrast, the Grassmann witness remains much closer to the population rate, suggesting that nonlinear undulation alone is less informative for identifying this particular pursuit behavior.
The joint SST witness, formed as the normalized sum of the Grassmann and SPD factor witnesses (Section~\ref{sec:methods_witness}), closely tracks the SPD curve.
Thus, we again see that the SPD factor accounts for most of the pursuit-agent recovery after normalization.

\begin{figure}
    \centering

    \includegraphics[width=0.95\textwidth]{ 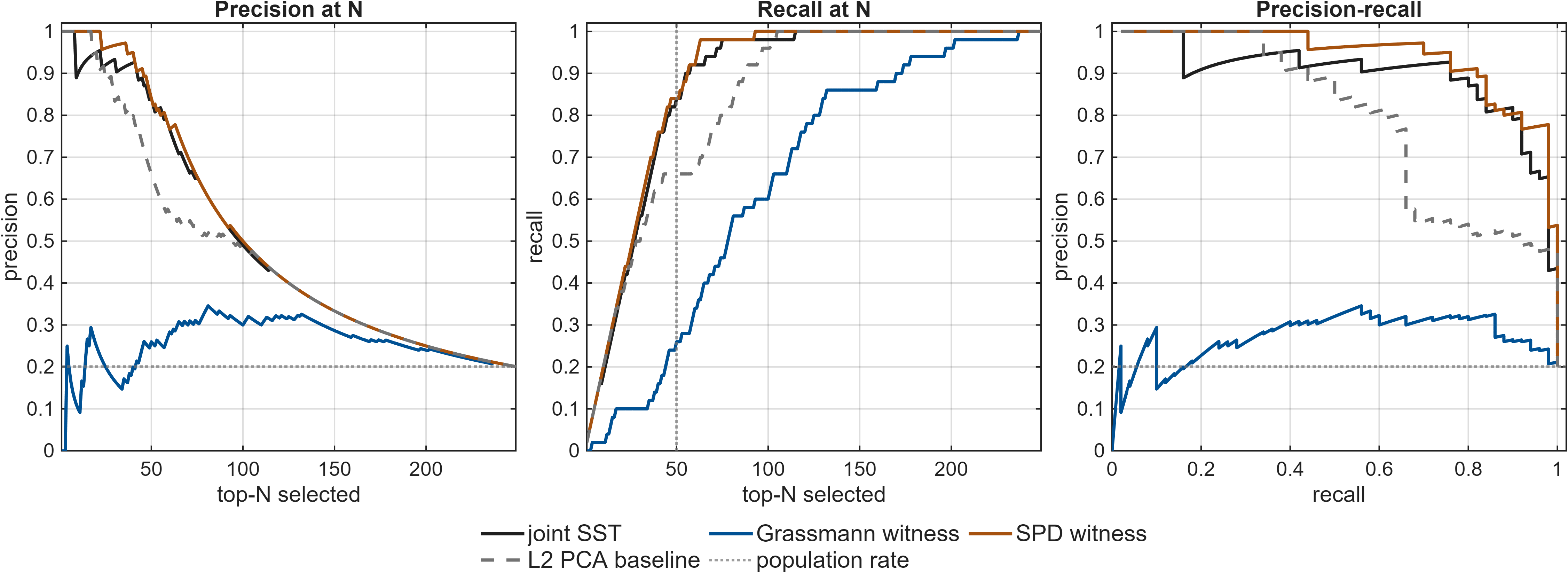}
    \vspace{2pt}

    \textbf{(a) SST-derived MMD witness scores}

    \vspace{8pt}

    \includegraphics[width=0.95\textwidth]{ 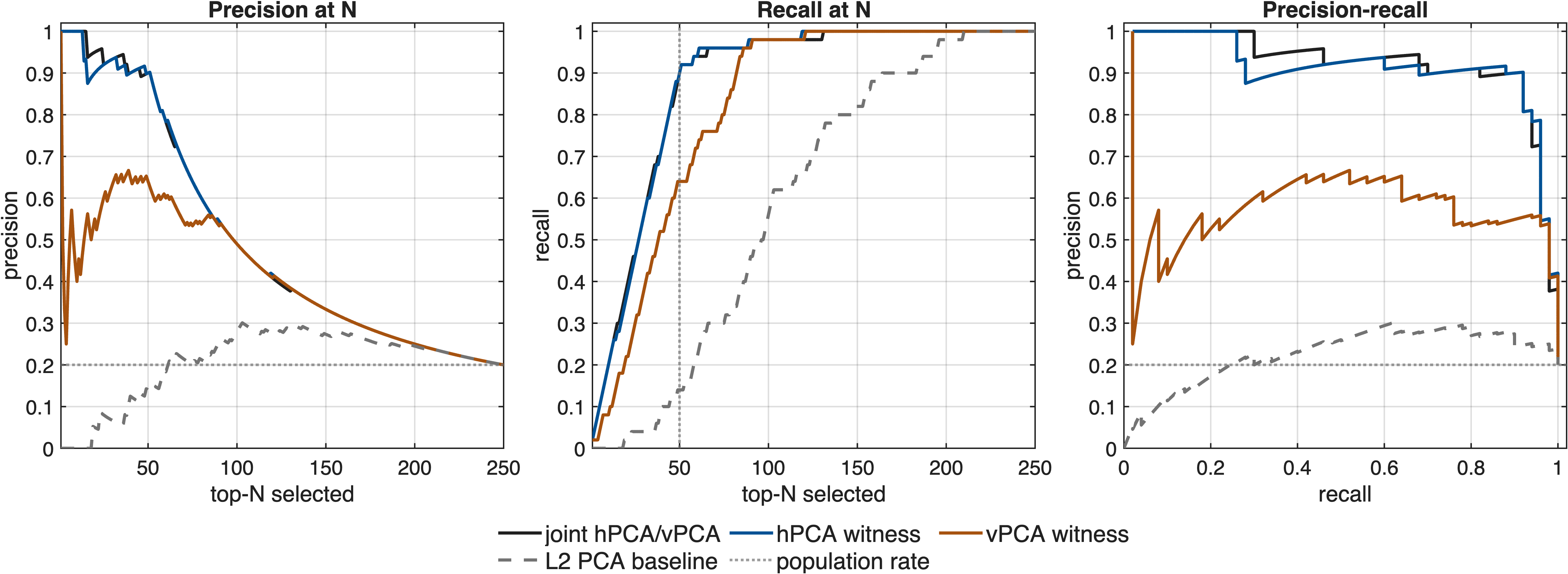}
    \vspace{2pt}

    \textbf{(b) FDA-derived functional MMD witness scores}

    \caption{Precision, recall, and precision--recall audits of known pursuit-agent recovery using MMD witness scores. Panel (a) compares rankings obtained from SST-derived MMD witness scores with an \(L^2\)-PCA baseline, while panel (b) compares rankings obtained from FDA-derived MMD witness scores with an \(L^2\)-PCA baseline. Precision above the population rate of \(0.20\) indicates enrichment for pursuit agents relative to random selection. 
    }
    \label{fig:results_witness_pr_comparison}
\end{figure}

\subsection{Functional Analysis of Engagement Dynamics}
\label{subsec:results_functional_engagement}


We next analyze each adversarial agent's distance to the opposing team center of mass using the elastic functional analysis described in Section~\ref{sec:fda}. Figure~\ref{fig:results_fda_mean_fft} compares the mean feature trajectory before and after alignment. 
It also shows the Fourier amplitudes of the detrended means as a diagnostic of the alignment.
Before alignment, similar behaviors occur at different times and are blurred when the trajectories are averaged.
Warping aligns these behaviors, making a recurring pattern presumed to represent a cycle of ``engage and defend''  more visible in the mean.
This alignment produces larger Fourier amplitudes at lower-to-mid frequencies.

\begin{figure}
    \centering
    \includegraphics[width=0.75\textwidth]{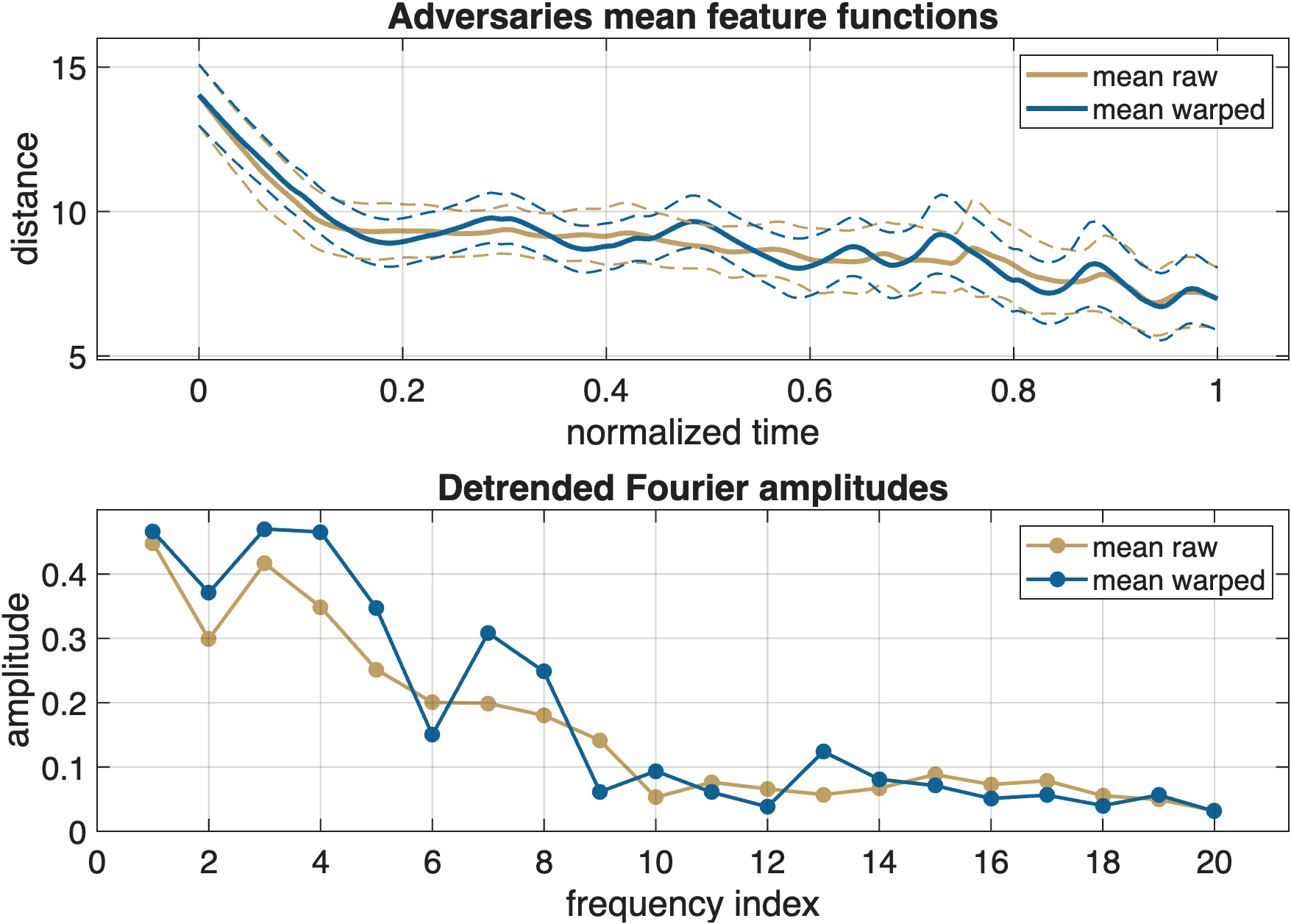}
    \caption{Mean raw and elastically warped adversary feature functions for distance to the opposing team center, together with their Fourier amplitudes. In the upper panel, solid lines represent the mean
feature functions, while dashed lines indicate
$\pm$ one pointwise standard deviation around the corresponding means.Fourier amplitudes are computed after removing the best-fit linear trend and omitting the zero-frequency component, so the lower panel emphasizes oscillatory structure rather than the overall decrease in distance.}
    \label{fig:results_fda_mean_fft}
\end{figure}

Figure~\ref{fig:results_fda_l2_vs_elastic} compares standard \(L^2\)-PCA applied to the normalized, unwarped adversarial feature trajectories with their elastic FDA representation.
The two panels use analogous but representation-specific distance scores. 
As described in Section~\ref{sec:methods_witness}, the standard \(L^2\)-PCA baseline applies PCA directly to the normalized, unaligned distance-to-opponent trajectories.
Trajectories are ranked by the Euclidean norm of their first five \(L^2\)-PCA score coordinates. We choose five coordinates to match the dimensions used for both SST and the vPCA/hPCA below.
Let \(\ell_i^{(1:5)}\) denote these scores for trajectory \(i\). 
We define
\begin{equation}
d_{L^2,i}
=
\|\ell_i^{(1:5)}\|_2,
\qquad
d_{L^2,i}^{\mathrm{norm}}
=
\frac{d_{L^2,i}}{\max_j d_{L^2,j}}.
\end{equation}
For the elastic FDA panel, trajectories are ranked by a product score computed from the first five hPCA and vPCA score coordinates (analogous to the SST product metric combining Grassmann and SPD scores). 
Let \(h_i^{(1:5)}\) and \(v_i^{(1:5)}\) denote the first five hPCA and vPCA scores for trajectory \(i\). 
We define
\begin{equation}
d_{\mathrm{FDA},i}
=
\left[
\left(\frac{\|h_i^{(1:5)}\|_2}{\max_j \|h_j^{(1:5)}\|_2}\right)^2
+
\left(\frac{\|v_i^{(1:5)}\|_2}{\max_j \|v_j^{(1:5)}\|_2}\right)^2
\right]^{1/2},
\end{equation}
and again normalize this quantity to \([0,1]\) for visualization. 
Small values indicate trajectories close to the dominant behavior in the corresponding score space, whereas large values indicate stronger departures. 
These departures may occur in timing, aligned shape, or both.
\begin{figure}
    \centering
    \includegraphics[width=0.475\linewidth]{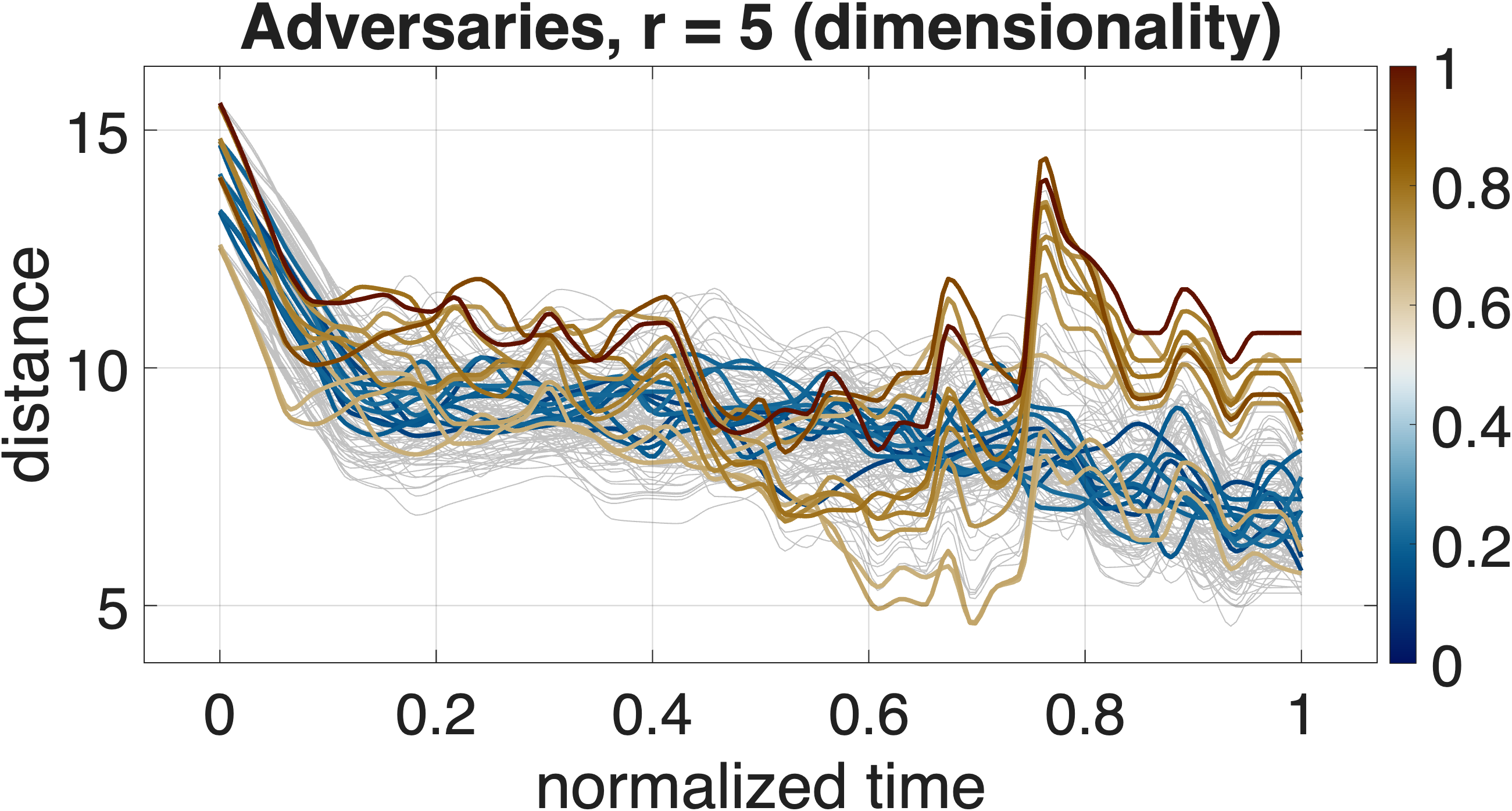}
    \includegraphics[width=0.475\linewidth]{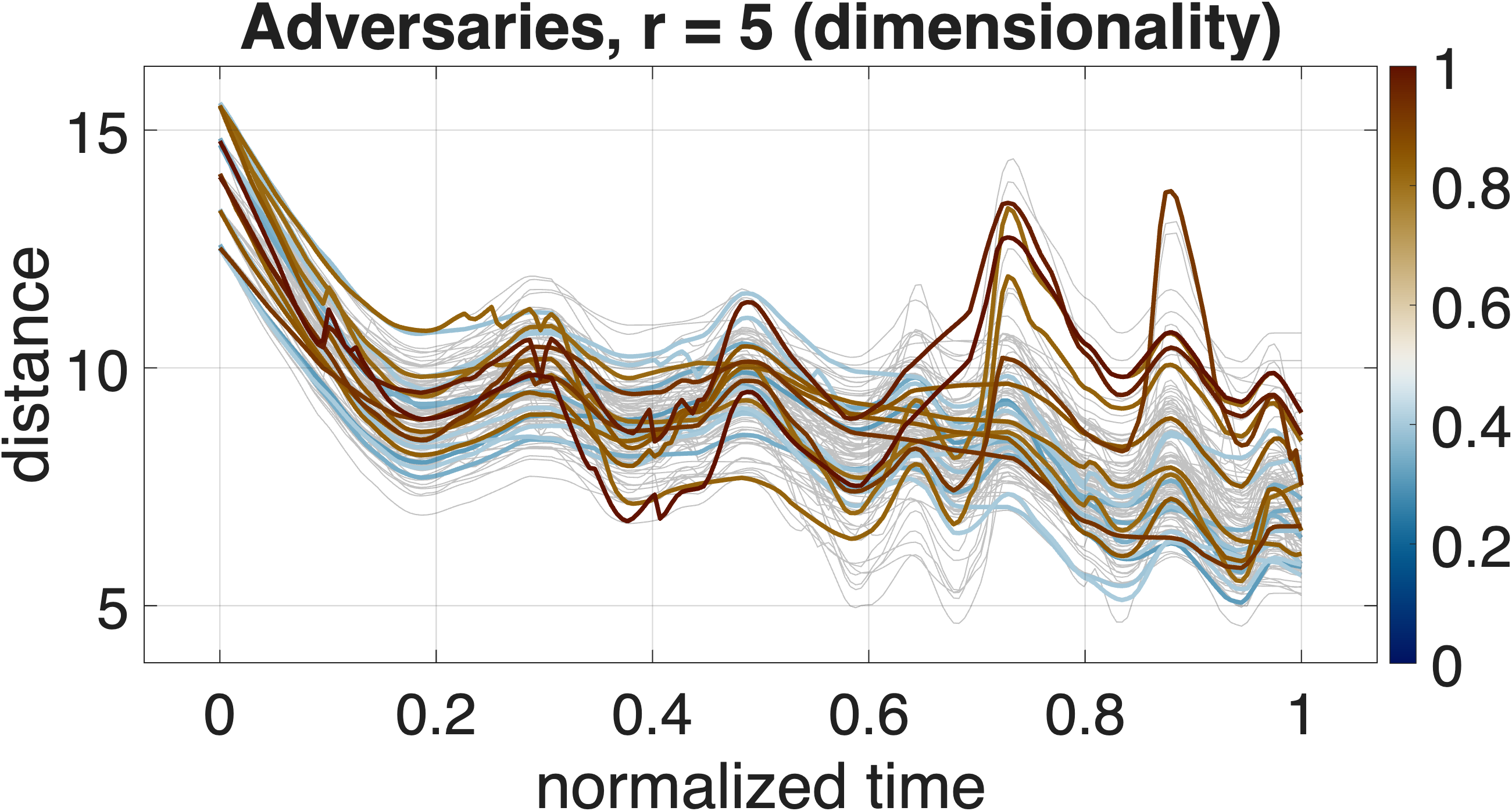}
    \caption{Comparison of standard \(L^2\)-PCA and elastic FDA representations for adversary distance-to-opposing-team-center trajectories over unit-normalized time. Gray curves show the full ensemble. Colored curves show the ten smallest and ten largest normalized distances under each representation. Left: original unwarped trajectories colored by distance in the first five \(L^2\)-PCA score coordinates. Right: elastically warped trajectories colored by the normalized FDA product score computed from the first five hPCA and vPCA score coordinates. The \(L^2\) representation combines timing and amplitude variation, whereas elastic FDA separates phase and amplitude structure before measuring departures from the ensemble mean in score space.}
    \label{fig:results_fda_l2_vs_elastic}
\end{figure}
The results are interpreted qualitatively, since adversaries maintain the standard SMAC policy and are not assigned pursuit labels. 

For the label-based MMD witness analysis (which compares \textit{between} ensembles), we switch to the allied ensemble because its known pursuit subgroup allows us to validate the witness rankings.
The FDA product distances show clearer separation in phase than in amplitude, so we focus on the hPCA scores. These scores describe the timing of engagement behavior.
Figure~\ref{fig:results_fda_hpca_discrepant} shows the hPCA-based MMD witness results for the normalized allied distance-to-opponent feature. 
Gray curves show the full warped ensemble. The colored panels separate trajectories by most and least discrepant hPCA scores, and color intensity represents absolute witness magnitude within each panel.
\begin{figure}
    \centering
    \includegraphics[width=1\textwidth]{ 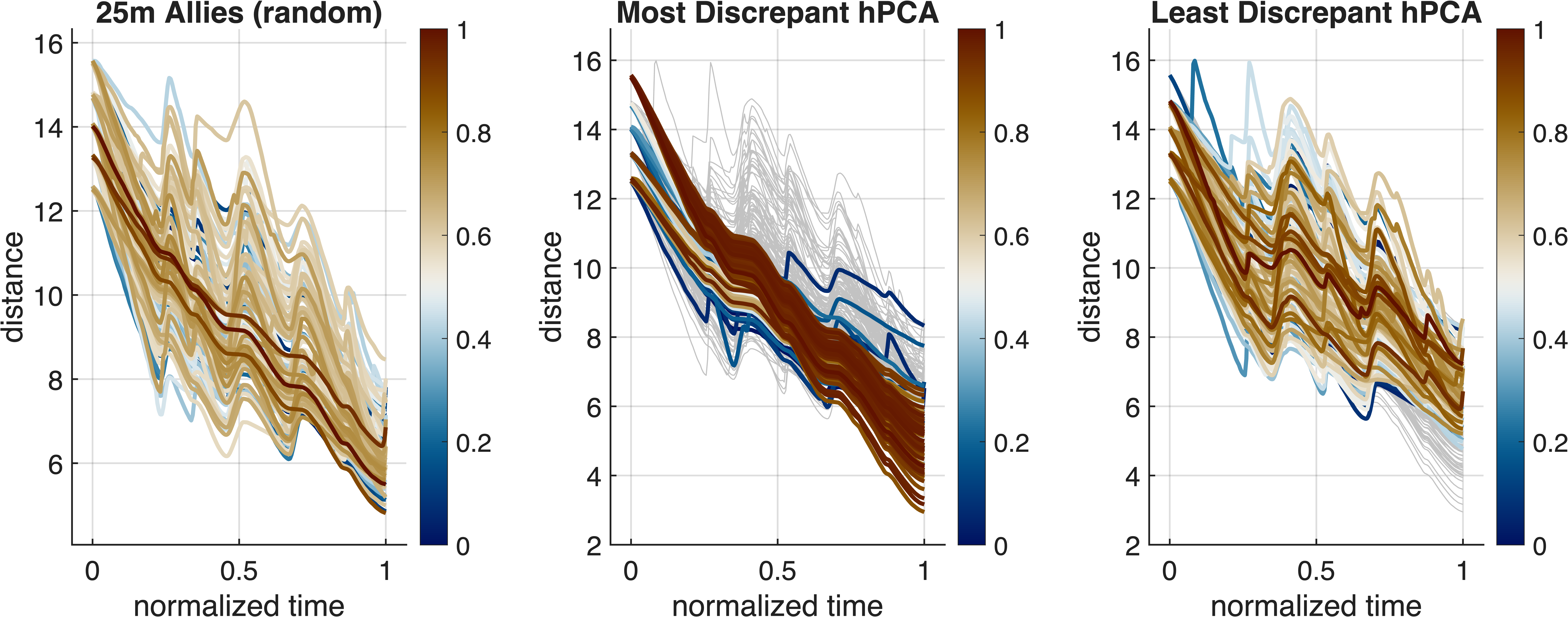}
    \caption{hPCA-factor MMD witness visualization for the allied distance-to-opponent feature. 
    The left panel shows the baseline ensemble. 
    The center and right panels show mixed-policy trajectories separated by most and least discrepant hPCA witness scores. 
    Within each panel, color indicates absolute witness magnitude normalized by the largest value in that panel; colors should not be compared across panels.
    }
    \label{fig:results_fda_hpca_discrepant}
\end{figure}
Figure~\ref{fig:results_witness_pr_comparison}(b) quantifies how well the hPCA witness ordering recovers the known allied pursuit subgroup. Trajectories are ranked from most to least discrepant by witness score, and precision--recall is computed against the held-out pursuit labels. The hPCA witness achieves strong enrichment above the population rate of \(50/250=0.20\), showing that engagement timing (as oppose to distance magnitude) provides a discriminative functional signature of the pursuit policy.
By contrast, standard $L^2$-PCA applied to the unaligned trajectories provides little separation: elastic alignment is needed to expose the timing differences in this experiment.

\section{Discussion}
\label{sec:discussion}

The results clarify what each representation contributes to policy delineation.
In our controlled experiment, SST geometry identifies whole-path departures, with the SPD component most strongly recovering the known pursuit subgroup. 
Elastic FDA reveals that engagement timing, captured by hPCA, is the most informative functional signature. 
MMD witness functions connect these representations to distribution-level separation by ranking the trajectories that most strongly distinguish the mixed-policy ensemble from the baseline. 
Together, these findings show that the aggressive pursuit policy manifests as both a geometric change in covered-ground scale and a functional change in when agents engage.

These findings also clarify the scope of the proposed approach. 
The framework is best viewed as a tool for interpretable behavior delineation from trajectories and simple derived signals. 
It does not infer full intent inference or identify the causes of an agent's internal decision process. 
Its utility depends on modeling choices, especially feature construction and normalization strategy (discussed further in Section~\ref{sec:limitations}).


Although demonstrated in StarCraft, the workflow applies more broadly to multi-agent settings in which trajectories and simple derived signals are primary sources of behavioral evidence. 
Its principal value is the interpretable integration of geometric, temporal, and distributional views.


\section{Limitations and Future Work}
\label{sec:limitations}

The present study is intended as a first controlled demonstration of the proposed trajectory-based discrepancy-analysis framework and of its potential utility for operational situational awareness. 
The objective is not to reproduce the full complexity of an operational environment. Instead,
we use a controlled setting with known behavioral changes. This lets us test whether geometric and functional representations can detect and locate those changes using trajectories alone.

The perturbations are scripted rather than learned, and the analysis is restricted to a single standard SMAC map with a homogeneous 25-versus-25 Marine setting. 
These choices help isolate policy effects, but they do not capture the full range of adaptive, partially observed, or environment-dependent behaviors that may arise in more realistic multi-agent settings.
More complex scenarios could be created using platforms such as SMAC-Talk~\cite{sol2026smactalk}, which uses natural-language communication to aid agent coordination and trust.

The functional analysis is also limited to one primary scalar feature: distance to the opposing team center of mass. 
This feature provides a direct proxy for engagement, but other policy differences may appear in signals such as local density, nearest-opponent distance, firing range, health loss, or team dispersion.
Future work should evaluate how feature choice affects separability and whether multiple features can be combined into a more robust functional representation.
The present experiments also contain only ten independent episodes per condition. Although each episode yields multiple agent trajectories, trajectories from the same episode are coupled through interaction and should not be interpreted as independent experimental replicates. 
Future studies should therefore evaluate the stability of the reported discrepancy measures over substantially larger numbers of independent episodes.

Several extensions follow naturally from this work. 
Future studies should evaluate a broader family of policy classes, including learned, adaptive, and potentially deceptive behaviors, as well as more subtle or overlapping perturbations. 
The framework should also be tested in higher-fidelity modeling and simulation environments with heterogeneous force compositions, dynamic mission objectives, terrain and environmental constraints, partial observability, degraded or contested sensing, missing trajectories, and varying numbers of interacting agents. 
A particularly important direction is to connect trajectory-level discrepancy detection with the analysis of alternative courses of action and evolving mission scenarios, where changes in coordination, role assignment, formation structure, engagement strategy, or adversarial response may provide early evidence of a shift in behavior. 
Such capabilities could support more scalable and repeatable analysis of large collections of simulated interactions while helping analysts identify the scenarios and behavioral deviations that warrant closer examination. 
More broadly, the present results provide an initial proof of concept for using interpretable trajectory representations to support behavior discrimination when direct access to agent policies is unavailable. Extending the framework to multimodal sensing, uncertainty-aware inference, online or streaming observations, and integration with higher-level modeling, simulation, and human decision-support workflows represents a natural path toward operational situational awareness applications.

\section{Conclusion}
\label{sec:conclusion}
This paper presented an interpretable framework for delineating policy-linked behavior from multi-agent trajectories. In a controlled wargaming setting, complementary geometric and functional representations distinguished a mixed-policy perturbation from a reference trajectory ensemble and identified trajectory-level signatures associated with the embedded pursuit subgroup. The SST analysis showed that pursuit behavior was expressed primarily through changes in generalized trajectory scale, while elastic functional analysis identified relative engagement timing as a complementary discriminative signature. MMD witness functions connected these representations to ensemble-level distributional differences and provided interpretable trajectory rankings without using individual policy assignments during representation construction or scoring. These results establish a controlled proof of concept for trajectory-based discrepancy analysis and motivate evaluation under broader policies, sensing conditions, and multi-agent environments. More broadly, the study demonstrates the potential of interpretable trajectory-based representations to support operational situational awareness when agent policies are hidden and motion observations constitute a primary source of behavioral evidence.

\section*{Acknowledgments}

These opinions, recommendations, findings, and conclusions do not necessarily reflect the views or policies of NIST or the United States Government. This publication is intended to capture external perspectives related to NIST technical work in applied and computational mathematics. External perspectives are included from industry, academia, government, and other organizations. This report was prepared as an account of a DARPA COMPASS collaboration; it is intended to document external perspectives; and does not represent official NIST positions.

Certain software is identified in this paper in order to specify the experimental procedure adequately.  Such identification is not intended to imply recommendation or endorsement of any product or service by NIST, nor is it intended to imply that the materials or equipment identified are necessarily the best available for the purpose.

This manuscript was edited with the assistance of various SI tools. SI was used to refine language, improve clarity, and enhance readability in accordance with the authors’ instructions. All content, scientific claims, and conclusions have been reviewed and verified by the authors to ensure accuracy and originality.

\section*{Declaration of Conflicting Interests}
The author(s) declared no potential conflicts of interest with respect to the research, authorship, and/or publication of this article.

\section*{Funding}
This research was conducted in support of the Defense Advanced Research Projects Agency (DARPA) COMPASS program under Agreement No. HR0011-25-3-0221. Any opinions, findings, conclusions, or recommendations expressed in this publication are those of the authors and do not necessarily reflect the views of DARPA or the U.S. Government.

\bibliographystyle{plain}
\bibliography{manuscript}

@article{grey2023separable,
  author = {Grey, Zachary J and Doronina, Olga A and Glaws, Andrew},
  title = "{Separable shape tensors for aerodynamic design}",
  journal = {Journal of Computational Design and Engineering},
  volume = {10},
  number = {1},
  pages = {468-487},
  year = {2023},
  month = {01},
  doi = {10.1093/jcde/qwac140}
}

@article{grey2024explainable,
  title={Explainable Binary Classification of Separable Shape Ensembles},
  author={Grey, Zachary and Fisher, Nicholas and Glaws, Andrew},
  journal={Journal of Mathematical Imaging and Vision},
  volume={68},
  number={5},
  year={2026},
  doi={10.1007/s10851-026-01337-2}
}

@article{vinyals2017starcraft,
  title={Starcraft ii: A new challenge for reinforcement learning},
  author={Vinyals, Oriol and Ewalds, Timo and Bartunov, Sergey and Georgiev, Petko and Vezhnevets, Alexander Sasha and Yeo, Michelle and Makhzani, Alireza and K{\"u}ttler, Heinrich and Agapiou, John and Schrittwieser, Julian and others},
  journal={arXiv preprint arXiv:1708.04782},
  year={2017}
}

@book{Jolliffe2002Principal,
  address = {New York},
  author = {Jolliffe, I. T.},
  booktitle = {Principal Component Analysis},
  comment = {(private-note)Full textbook. I have printed some bits; relevant bit for atm sci is {\S}4.3.},
  doi = {10.1007/b98835},
  isbn = {0-387-95442-2},
  publisher = {Springer-Verlag},
  series = {Springer Series in Statistics},
  title = {Principal Component Analysis},
  url = {http://www.springer.com/statistics/statistical+theory+and+methods/book/978-0-387-95442-4},
  year = 2002
}

@inproceedings{samvelyan2019starcraft,
author = {Samvelyan, Mikayel and Rashid, Tabish and Schroeder de Witt, Christian and Farquhar, Gregory and Nardelli, Nantas and Rudner, Tim G. J. and Hung, Chia-Man and Torr, Philip H. S. and Foerster, Jakob and Whiteson, Shimon},
title = {The StarCraft Multi-Agent Challenge},
year = {2019},
isbn = {9781450363099},
publisher = {International Foundation for Autonomous Agents and Multiagent Systems},
address = {Richland, SC},
booktitle = {Proceedings of the 18th International Conference on Autonomous Agents and MultiAgent Systems},
pages = {2186–2188},
numpages = {3},
location = {Montreal QC, Canada},
series = {AAMAS '19}
}

@article{torabi2018generative,
  title={Generative adversarial imitation from observation},
  author={Torabi, Faraz and Warnell, Garrett and Stone, Peter},
  journal={arXiv preprint arXiv:1807.06158},
  year={2018}
}

@article{ng2000irl,
  title={Algorithms for Inverse Reinforcement Learning},
  author={Ng, Andrew Y. and Russell, Stuart},
  journal={Proceedings of the 17th International Conference on Machine Learning (ICML)},
  pages={663--670},
  year={2000}
}

@article{fletcher2004principal,
  title={Principal geodesic analysis for the study of nonlinear statistics of shape},
  author={Fletcher, P Thomas and Lu, Conglin and Pizer, Stephen M and Joshi, Sarang},
  journal={IEEE transactions on medical imaging},
  volume={23},
  number={8},
  pages={995--1005},
  year={2004},
  publisher={IEEE}
}

@article{bendokat2020grassmann,
  title = {A Grassmann manifold handbook: basic geometry and computational aspects},
  volume = {50},
  ISSN = {1572-9044},
  url = {http://dx.doi.org/10.1007/s10444-023-10090-8},
  DOI = {10.1007/s10444-023-10090-8},
  number = {1},
  journal = {Advances in Computational Mathematics},
  publisher = {Springer Science and Business Media LLC},
  author = {Bendokat,  Thomas and Zimmermann,  Ralf and Absil,  P.-A.},
  year = {2024},
  month = Jan 
}

@inproceedings{abbeel2004apprenticeship,
  title={Apprenticeship learning via inverse reinforcement learning},
  author={Abbeel, Pieter and Ng, Andrew Y},
  booktitle={Proceedings of the twenty-first international conference on Machine learning},
  year={2004}
}

@article{tucker2013generative,
  title={Generative Models for Functional Data Using Phase and Amplitude Separation},
  author={Tucker, J. Derek and Wu, Wei and Srivastava, Anuj},
  journal={Computational Statistics \& Data Analysis},
  volume={61},
  pages={50--66},
  year={2013},
  publisher={Elsevier}
}

@article{gretton2012kernel,
  title={A Kernel Two-Sample Test},
  author={Gretton, Arthur and Borgwardt, Karsten M. and Rasch, Malte J. and Sch{\"o}lkopf, Bernhard and Smola, Alexander},
  journal={Journal of Machine Learning Research},
  volume={13},
  number={25},
  pages={723--773},
  year={2012}
}

@article{omidshafiei2022beyond,
  title={Beyond rewards: A hierarchical perspective on offline multiagent behavioral analysis},
  author={Omidshafiei, Shayegan and Kapishnikov, Andrei and Assogba, Yannick and Dixon, Lucas and Kim, Been},
  journal={Advances in Neural Information Processing Systems},
  volume={35},
  pages={3444--3460},
  year={2022}
}

@inproceedings{chen2024variational,
  series = {IJCAI-2025},
  title = {Variational Offline Multi-agent Skill Discovery},
  url = {http://dx.doi.org/10.24963/ijcai.2025/538},
  DOI = {10.24963/ijcai.2025/538},
  booktitle = {Proceedings of the Thirty-Fourth International Joint Conference on Artificial Intelligence},
  publisher = {International Joint Conferences on Artificial Intelligence Organization},
  author = {Chen,  Jiayu and Lan,  Tian and Aggarwal,  Vaneet},
  year = {2025},
  month = Sept,
  pages = {4833–4841},
  collection = {IJCAI-2025}
}

@article{hou2026swarm,
  title = {Distributed Machine Learning for Autonomous Agent Swarm: A Survey},
  volume = {28},
  ISSN = {2373-745X},
  url = {http://dx.doi.org/10.1109/COMST.2025.3594713},
  DOI = {10.1109/comst.2025.3594713},
  journal = {IEEE Communications Surveys \& Tutorials},
  publisher = {Institute of Electrical and Electronics Engineers (IEEE)},
  author = {Hou,  Xiangwang and Wang,  Jingjing and Du,  Jun and Jiang,  Chunxiao and Ren,  Yong},
  year = {2026},
  pages = {1597–1636}
}

@article{rizk2019robots,
  title = {Cooperative Heterogeneous Multi-Robot Systems: A Survey},
  volume = {52},
  ISSN = {1557-7341},
  url = {http://dx.doi.org/10.1145/3303848},
  DOI = {10.1145/3303848},
  number = {2},
  journal = {ACM Computing Surveys},
  publisher = {Association for Computing Machinery (ACM)},
  author = {Rizk,  Yara and Awad,  Mariette and Tunstel,  Edward W.},
  year = {2019},
  month = Apr,
  pages = {1–31}
}

@article{ma2026wargaming,
  title = {Overview of Intelligent Game: From Game AI to Military Combat Simulation},
  volume = {10},
  ISSN = {2398-7294},
  url = {http://dx.doi.org/10.26599/IJCS.2024.9100027},
  DOI = {10.26599/ijcs.2024.9100027},
  number = {2},
  journal = {International Journal of Crowd Science},
  publisher = {Tsinghua University Press},
  author = {Ma,  Wanpeng and Xiao,  Yang and Wang,  Liping and Lv,  Shaojie and Sun,  Xiaoting and Ding,  Qiancheng},
  year = {2026},
  month = "June",
  pages = {94–105}
}

@article{zheng2015trajectorymining,
  title = {Trajectory Data Mining: An Overview},
  volume = {6},
  ISSN = {2157-6912},
  url = {http://dx.doi.org/10.1145/2743025},
  DOI = {10.1145/2743025},
  number = {3},
  journal = {ACM Transactions on Intelligent Systems and Technology},
  publisher = {Association for Computing Machinery (ACM)},
  author = {Zheng,  Yu},
  year = {2015},
  month = May,
  pages = {1–41}
}

@article{ziyi2023bball,
  title = {Multi-Agent Deep-Learning Based Comparative Analysis of Team Sport Trajectories},
  volume = {11},
  ISSN = {2169-3536},
  url = {http://dx.doi.org/10.1109/ACCESS.2023.3269287},
  DOI = {10.1109/access.2023.3269287},
  journal = {IEEE Access},
  publisher = {Institute of Electrical and Electronics Engineers (IEEE)},
  author = {Ziyi,  Zhang and Bunker,  Rory and Takeda,  Kazuya and Fujii,  Keisuke},
  year = {2023},
  pages = {43305–43315}
}

@article{toohey2015trajectory,
  title = {Trajectory similarity measures},
  volume = {7},
  ISSN = {1946-7729},
  url = {http://dx.doi.org/10.1145/2782759.2782767},
  DOI = {10.1145/2782759.2782767},
  number = {1},
  journal = {SIGSPATIAL Special},
  publisher = {Association for Computing Machinery (ACM)},
  author = {Toohey,  Kevin and Duckham,  Matt},
  year = {2015},
  month = May,
  pages = {43–50}
}

@inproceedings{alahi2016social,
  title = {Social LSTM: Human Trajectory Prediction in Crowded Spaces},
  url = {http://dx.doi.org/10.1109/CVPR.2016.110},
  DOI = {10.1109/cvpr.2016.110},
  booktitle = {2016 IEEE Conference on Computer Vision and Pattern Recognition (CVPR)},
  publisher = {IEEE},
  author = {Alahi,  Alexandre and Goel,  Kratarth and Ramanathan,  Vignesh and Robicquet,  Alexandre and Fei-Fei,  Li and Savarese,  Silvio},
  year = {2016},
  pages = {961–971}
}

@inproceedings{gupta2018social,
  title = {Social GAN: Socially Acceptable Trajectories with Generative Adversarial Networks},
  url = {http://dx.doi.org/10.1109/CVPR.2018.00240},
  DOI = {10.1109/cvpr.2018.00240},
  booktitle = {2018 IEEE/CVF Conference on Computer Vision and Pattern Recognition},
  publisher = {IEEE},
  author = {Gupta,  Agrim and Johnson,  Justin and Fei-Fei,  Li and Savarese,  Silvio and Alahi,  Alexandre},
  year = {2018},
  pages = {2255–2264}
}

@inbook{salzmann2020trajectron,
  title = {Trajectron++: Dynamically-Feasible Trajectory Forecasting with Heterogeneous Data},
  ISBN = {9783030585235},
  ISSN = {1611-3349},
  url = {http://dx.doi.org/10.1007/978-3-030-58523-5_40},
  DOI = {10.1007/978-3-030-58523-5_40},
  booktitle = {Computer Vision – ECCV 2020},
  publisher = {Springer International Publishing},
  author = {Salzmann,  Tim and Ivanovic,  Boris and Chakravarty,  Punarjay and Pavone,  Marco},
  year = {2020},
  pages = {683–700}
}

@inproceedings{li2018t2vec,
  title = {Deep Representation Learning for Trajectory Similarity Computation},
  url = {http://dx.doi.org/10.1109/ICDE.2018.00062},
  DOI = {10.1109/icde.2018.00062},
  booktitle = {2018 IEEE 34th International Conference on Data Engineering (ICDE)},
  publisher = {IEEE},
  author = {Li,  Xiucheng and Zhao,  Kaiqi and Cong,  Gao and Jensen,  Christian S. and Wei,  Wei},
  year = {2018},
  month = Apr,
  pages = {617–628}
}

@inproceedings{chang2023trajcl,
  title = {Contrastive Trajectory Similarity Learning with Dual-Feature Attention},
  url = {http://dx.doi.org/10.1109/ICDE55515.2023.00224},
  DOI = {10.1109/icde55515.2023.00224},
  booktitle = {2023 IEEE 39th International Conference on Data Engineering (ICDE)},
  publisher = {IEEE},
  author = {Chang,  Yanchuan and Qi,  Jianzhong and Liang,  Yuxuan and Tanin,  Egemen},
  year = {2023},
  month = Apr,
  pages = {2933–2945}
}

@article{taghizadeh2021meaningful,
  title = {How meaningful are similarities in deep trajectory representations?},
  volume = {98},
  ISSN = {0306-4379},
  url = {http://dx.doi.org/10.1016/j.is.2019.101452},
  DOI = {10.1016/j.is.2019.101452},
  journal = {Information Systems},
  publisher = {Elsevier BV},
  author = {Taghizadeh,  Saeed and Elekes,  Abel and Sch\"{a}ler,  Martin and B\"{o}hm,  Klemens},
  year = {2021},
  month = May,
  pages = {101452}
}

@misc{sol2026smactalk,
  doi = {10.48550/ARXIV.2606.04202},
  url = {https://arxiv.org/abs/2606.04202},
  author = {Sol,  Joel and Najjaran,  Homayoun},
  title = {SMAC-Talk: A Natural Language Extension of the StarCraft Multi-Agent Challenge for Large Language Models},
  publisher = {arXiv},
  year = {2026},
  copyright = {Creative Commons Attribution Non Commercial No Derivatives 4.0 International}
}






\end{document}